\documentclass[aps,prl,onecolumn,reprint,showpacs,floatfix]{revtex4}

\usepackage{graphicx,subfigure}
\usepackage{amsfonts,amsmath} \usepackage{bm} \usepackage{dcolumn}
\usepackage{epsfig} \usepackage{latexsym}
\usepackage{graphicx}
\usepackage{multirow}
\usepackage{color}
\usepackage{hyperref}
\begin{document}


\title{Classical Chaos as a Fast Scrambler}

\author{Wenfu Cao$^{a}$}

\author{Siyan Chen$^{b}$}

\author{Hongsheng Zhang$^{a,\ast}$}

\affiliation{$^a$ School of Physics and Technology, University of Jinan, 336 West Road of Nan Xinzhuang, Jinan, Shandong 250022, China\\
$^b$ School of Data Science, Zhejiang University of Finance and Economics, No. 18 Xueyuan Street, Xiasha Higher Education Zone, Hangzhou, Zhejiang 310018, China}


\begin{abstract}

Fast scrambling---logarithmically fast information spreading---is a hallmark of quantum many-body systems and black holes. We show that purely classical Hamiltonian chaos does the same. Chaos exponentially amplifies finite microscopic precision, destroying the information recoverable from a time-reversed trajectory, with an information-loss time $t_q\sim\lambda^{-1}\ln N_{\rm res}$ set by the resolvable phase-space capacity. Kerr orbits in a magnetic field obey this law and match the fast Lyapunov indicator. Classical chaos thus emulates quantum scrambling, offering a platform for quantum-information research.
\end{abstract}

\pacs{04.70.Bw, 05.45.Mt, 89.70.Cf}

\maketitle

\renewcommand{\thefootnote}{\fnsymbol{footnote}}
\setcounter{footnote}{0}
\footnotetext[1]{Corresponding author: sps\_zhanghs@ujn.edu.cn}

{\em Introduction.}\;\;\;
Fast scrambling refers to the rapid delocalization of initially localized quantum information over many degrees of freedom, so that it cannot be recovered from simple or local subsystems. Sekino and Susskind conjectured that the fastest scramblers require a time that grows only logarithmically with the number of degrees of freedom, with matrix quantum mechanics saturating this scaling and black holes serving as natural candidates for the fastest scramblers \cite{Sekino:2008he}. This idea was later sharpened in quantum chaos through out-of-time-ordered correlators (OTOCs). Maldacena, Shenker, and Stanford established a universal bound on the growth rate of chaos in thermal quantum systems and showed that semiclassical OTOC growth leads to an Ehrenfest-type logarithmic time scale \cite{Maldacena:2015waa}. Information-theoretic formulations further relate OTOC decay to the delocalization of information as measured by mutual information \cite{Hosur:2015ylk}. Taken together, these results motivate a structural viewpoint: logarithmic scrambling times arise when an initially microscopic perturbation grows exponentially until it reaches the scale at which information is probed. Because this structure is normally realized by quantum many-body dynamics, fast scrambling is widely regarded as an intrinsically quantum phenomenon and as the defining dynamical signature of black holes. The central question of this Letter is whether it is genuinely so.

Time reversal provides a natural way to probe this loss of recoverable information. The Loschmidt echo measures the ability of a complex system to return to its initial state after an imperfect reversal, and has been used as a diagnostic of dynamical stability, irreversibility, and sensitivity to perturbations in quantum chaos, nuclear magnetic resonance, microwave cavities, and classical-wave systems \cite{Goussev:2012swt}. At the same time, the relation between OTOC growth and Lyapunov exponents is not a simple identity. Rozenbaum, Ganeshan, and Galitski showed in the kicked rotor that the OTOC growth rate corresponds to a particular phase-space average of trajectory divergence and need not coincide with the conventional maximal Lyapunov exponent \cite{Rozenbaum:2016mmv}. The broader question of how classical structures can reproduce quantum information structures has also appeared in recent action-based constructions, where certain quantum wave functions are reconstructed from multivalued classical least actions and densities propagated along classical paths \cite{Lohmiller:2024xxp}. Although such results address a different problem from chaotic scrambling, they highlight the same conceptual issue: in what sense can classical dynamics reproduce information structures usually associated with quantum theory? For the present problem, a classical counterpart of quantum scrambling should not be obtained by mechanically copying a specific quantum correlator. It should instead be based on a directly operational question: after a trajectory is evolved forward and then time-reversed, how much recoverable information about the original trajectory remains in the reversed one?

Here we answer this question affirmatively. We show that a purely classical, Hamiltonian-reversible chaotic system exhibits the same logarithmic information-loss time as quantum fast scrambling, provided that two unavoidable resolutions are kept distinct: the microscopic precision of the trajectory and the coarse graining used to construct observable probability distributions. To this end we introduce the time-reversal mutual information (TRMI). TRMI does not ask whether individual trajectory points return to their mathematical initial values with infinite precision. Rather, after the trajectory data are binned at a prescribed coarse-grained scale, it quantifies how much recoverable information about the forward trajectory is retained by the time-reversed trajectory. Regular orbits are insensitive to microscopic round-off errors or controlled perturbations and remain strongly correlated with their past after reversal, giving TRMI close to unity. Chaotic orbits exponentially amplify these microscopic uncertainties until they cross the coarse-grained observational scale and eventually decorrelate the reversed trajectory from the original one, driving TRMI toward zero. The resulting information-loss time grows only logarithmically with the number of microscopic cells that fit inside a macroscopic phase-space scale. This is classical fast scrambling: the same information-dynamical structure that underlies quantum fast scrambling, realized with no quantum ingredient. The relevant capacity is a finite-precision classical phase-space capacity rather than a Hilbert-space dimension or black-hole entropy. Because it requires neither a Hilbert space nor entanglement, the mechanism is available in any chaotic Hamiltonian system, making classical chaos a controllable platform for emulating the information dynamics of quantum scrambling, with relevance to quantum information and quantum computing.

{\em Relativistic chaos model and benchmark diagnostics.}\;\;\;
We test this finite-resolution information-loss mechanism in relativistic orbital dynamics, where integrability and its breakdown are sharply controlled. Geodesic motion in the Kerr spacetime is completely integrable: stationarity and axial symmetry provide the conserved energy $E$ and axial angular momentum $L_z$, while the hidden symmetry encoded in a second-rank Killing tensor gives the Carter constant $Q$ \cite{Carter:1968ks}. Together with the mass-shell constraint, these constants separate the Hamilton-Jacobi equation and provide a regular baseline for time-reversal recovery.

Relativistic orbital chaos appears once this integrable structure is perturbed. External electromagnetic fields \cite{Kopacek:2014moa, Xu:2024ble}, non-Kerr multipoles \cite{Gair:2007kr, Contopoulos:2011dz}, matter distributions \cite{Semerak:2010lzj}, spin-curvature coupling \cite{Suzuki:1996gm, Hartl:2003da}, or modified-gravity backgrounds can break the hidden symmetry associated with the Carter constant and couple the radial and polar degrees of freedom \cite{Li:2018wtz}. Here we use a standard non-integrable example: a charged test particle moving around a Kerr black hole immersed in an external uniform magnetic field. The field is described by the Wald potential and is treated in the test-field approximation, so that the background geometry remains Kerr. The energy and axial angular momentum remain conserved, but the electromagnetic coupling destroys the Carter constant and generates chaotic motion in appropriate regions of parameter space.

Chaos in such systems is usually diagnosed by geometric or orbit-divergence indicators. Poincare sections provide an intuitive distinction between periodic, quasiperiodic, and chaotic motion, but they depend on the chosen section and are most useful for low-dimensional effective phase spaces. Lyapunov exponents measure the average exponential separation of nearby trajectories, yet in general relativity their numerical use can be affected by the choice of time parameter, coordinate representation, finite integration time, and the need for variational equations or shadow trajectories \cite{Wu:2003pe}. The Fast Lyapunov Indicator (FLI) is a widely used and efficient variant, but it still relies on a nearby orbit, an initial separation, possible renormalization, and empirical thresholds; near regular-chaotic transitions, these geometric indicators often require additional interpretation \cite{Wu:2006rx}.

Information-theoretic diagnostics provide a complementary route. Previous work on mutual information for particle pairs (MIPP) showed that information measures can identify orbital-state transitions in curved spacetime and can be particularly useful in regimes where FLI requires careful interpretation \cite{Cao:2024rvo}. The TRMI introduced here follows this direction but changes the operational question. Instead of comparing the correlation between two particles, it compares the recoverable information between a single forward trajectory and its time-reversed counterpart after both are represented by coarse-grained probability distributions \cite{Cao:2026qvy}. It therefore removes the need for a shadow trajectory while directly linking chaos detection to the amplification of microscopic precision errors into coarse-grained time-reversal information loss.

{\em TRMI and finite-resolution theory.}\;\;\;
Let $X$ denote the coarse-grained state sampled from the forward trajectory and $Y$ the corresponding state sampled after time reversal. The bin width $\Delta x$ defines the observational coarse graining used to construct the probability distribution, while $\Delta_0$ denotes the microscopic precision of the reversal, set either by round-off error or by a controlled perturbation. We quantify recoverability by the Shannon mutual information $I(X;Y)$ \cite{Shannon1948, Parrondo:2015, Cai:2017ihd}. Since the microscopic perturbation changes the correlation between the forward and reversed states but not the macroscopic support of the orbit, $H(X)\simeq H(Y)$, and therefore
\begin{equation}
    I(X;Y)\simeq H(X)-H(Y|X).
\end{equation}
We define the normalized time-reversal mutual information as
\begin{equation}\label{eq:TRMI_def}
    \text{TRMI}(t)=\frac{I(X;Y)}{H(X)}
    \simeq \frac{H(X)-H(Y|X)}{H(X)} .
\end{equation}

For a regular orbit, the microscopic perturbation remains below the coarse-graining scale and $H(Y|X)\simeq0$, giving $\text{TRMI}\simeq1$. For a chaotic orbit, the microscopic uncertainty grows as $\Delta(t)=\Delta_0 e^{\lambda t}$. Once this uncertainty is resolved by the coarse graining, the reversed state spreads over different bins. Using the maximum-entropy distribution consistent with the variance $\Delta^2(t)$, together with the standard binning correction, gives \cite{Jaynes:1957zza, Jaynes:1957zz}
\begin{equation}
    H(Y|X)\simeq
    \ln\!\left(\frac{\sqrt{2\pi e}\Delta_0}{\Delta x}\right)
    +\lambda t .
\end{equation}
Thus the time-reversal mutual information decays linearly in the chaotic regime.

For numerical and operational purposes, the formal condition $I(X;Y)=0$ is not the most natural definition for finite samples and finite binning. We therefore define an operational information-loss time $t_q$ by the threshold condition
\begin{equation}
    \text{TRMI}(t_q)=q,\qquad 0<q<1 .
\end{equation}
Using Eq.~(\ref{eq:TRMI_def}), this gives
\begin{equation}
    t_q=\frac{1}{\lambda}
    \left[
    (1-q)H(X)+\ln\!\left(\frac{\Delta x}{\Delta_0}\right)
    -\frac{1}{2}\ln(2\pi e)
    \right].
\end{equation}
For a fixed threshold $q$, a fixed orbit, and a fixed coarse graining, $q$, $H(X)$, and $\Delta x$ are independent of the microscopic precision $\Delta_0$ and only set the intercept of $t_q$ as a function of $\ln(1/\Delta_0)$. Equivalently, defining the threshold-dependent entropy length $L_{\rm eff}^{(q)}\equiv \Delta x\,e^{(1-q)H(X)}$, this expression may be written, up to the constant $-\frac{1}{2}\ln(2\pi e)$, as
\begin{equation}
    t_q\simeq \lambda^{-1}\ln N_{\rm res}^{(q)},\qquad
    N_{\rm res}^{(q)}\sim \frac{L_{\rm eff}^{(q)}}{\Delta_0}.
\end{equation}
Here $N_{\rm res}^{(q)}$ counts the effective number of distinguishable microscopic cells resolved within the threshold-dependent entropy-weighted support of the trajectory. It is not a thermodynamic entropy or a Hilbert-space dimension, but it plays the role of a finite-precision state capacity in the classical problem. The choice of $q$ changes only the intercept, not the logarithmic dependence on $\Delta_0$. This is the sense in which TRMI realizes a finite-precision classical counterpart of the logarithmic scrambling-time structure.

{\em Numerical verification.}\;\;\;
We now test two consequences of the theory. First, TRMI should distinguish regular and chaotic relativistic orbits. Second, the time at which TRMI loses recoverable information should obey the finite-precision logarithmic scaling derived above.

\begin{figure}[!htbp]
\begin{center}
\includegraphics[width=0.78\columnwidth]{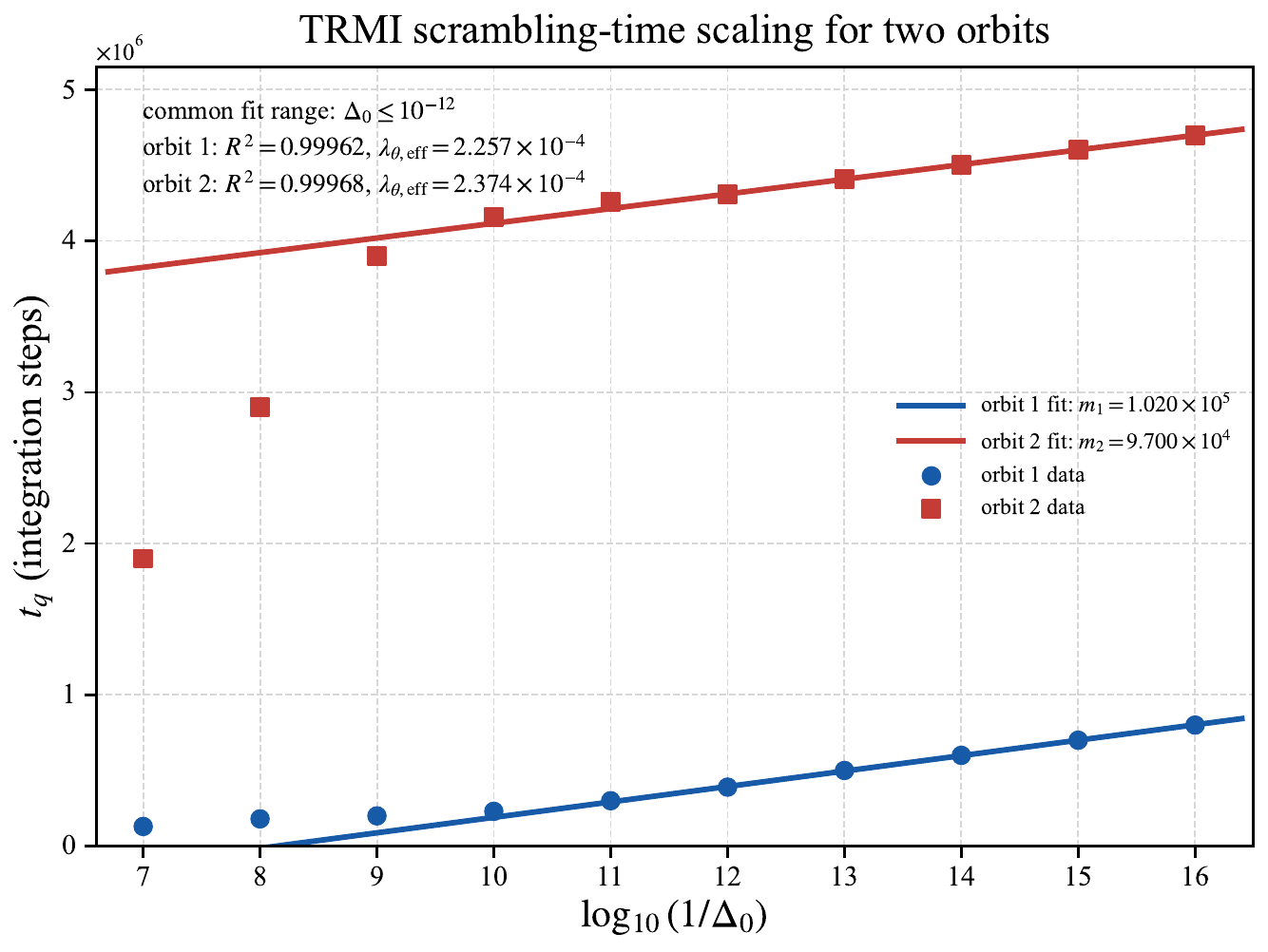}
\caption{Finite-precision scaling of the TRMI information-loss time for two chaotic charged-particle orbits. Orbit 1, located in the strong-field region, has $E=0.905$, $L_z=2.0$, $B=0.1$, $a=0.99$, $r_0=1.8$, $\theta_0=\pi/2$, $\phi_0=0$, and $p_{r,0}=0$. Orbit 2, initialized far from the black hole, has $E=0.998$, $L_z=4.6$, $B=10^{-3}$, $a=0.5$, $r_0=60$, $\theta_0=\pi/2$, $\phi_0=0$, and $p_{r,0}=0$; in both cases $p_{\theta,0}$ is fixed by the Hamiltonian constraint. The integration step is $h=0.1$, and $n_q$ is the number of steps required for TRMI to first reach $q=0.5$, so the coordinate time is $t_q=h n_q$. Solid lines are fits over the common asymptotic range $\Delta_0\leq10^{-12}$. The fitted slopes are $m_1=1.020\times10^5$ and $m_2=9.700\times10^4$ steps per decade, with $R_1^2=0.99962$ and $R_2^2=0.99968$; Eq.~(\ref{eq:lambda_eff_from_slope}) gives $\lambda_{\theta,\mathrm{eff}}^{(1)}=2.257\times10^{-4}$ and $\lambda_{\theta,\mathrm{eff}}^{(2)}=2.374\times10^{-4}$.}
\label{fig:scaling}
\end{center}
\end{figure}

All TRMI values are computed from a global time-reversal protocol. For each parameter set, we first integrate one forward trajectory in the Kerr spacetime with the Wald electromagnetic potential for up to $10^7$ integration steps using an eighth-order Runge-Kutta scheme \cite{Wald:1974np, Wu:2021rrd}. The parameter scans use step size $h=0.01$, whereas the controlled finite-precision runs in Fig.~\ref{fig:scaling} use $h=0.1$; in the latter case a recorded crossing after $n_q$ integration steps corresponds to the coordinate time $t_q=h n_q$. Numerical stability is monitored by energy conservation, with the relative error maintained at the level of $10^{-10}$ over the evolution. We then take the final phase-space point as the initial point for the reversed evolution. In the finite-precision scaling test this final point is perturbed by a microscopic amplitude $\Delta_0$, while in the parameter scans the perturbation is supplied only by numerical round-off. Starting from this final state, the reversed orbit is obtained by integrating the same equations for the same duration after changing the step size from $h$ to $-h$. The paired samples are constructed in the time-reversal order: the last point of the forward trajectory is paired with the first point of the reversed trajectory, the penultimate forward point with the second reversed point, and so on. For each paired sample we use the bounded polar variable $x=\cos\theta\in[-1,1]$ and divide this interval into $10^4$ bins. The resulting paired bin indices define the joint distribution of the forward variable $X$ and the reversed variable $Y$, from which TRMI is computed.

\begin{figure}[!htbp]
\begin{center}
\subfigure[FLI vs. $B$]{\includegraphics[width=0.4\columnwidth]{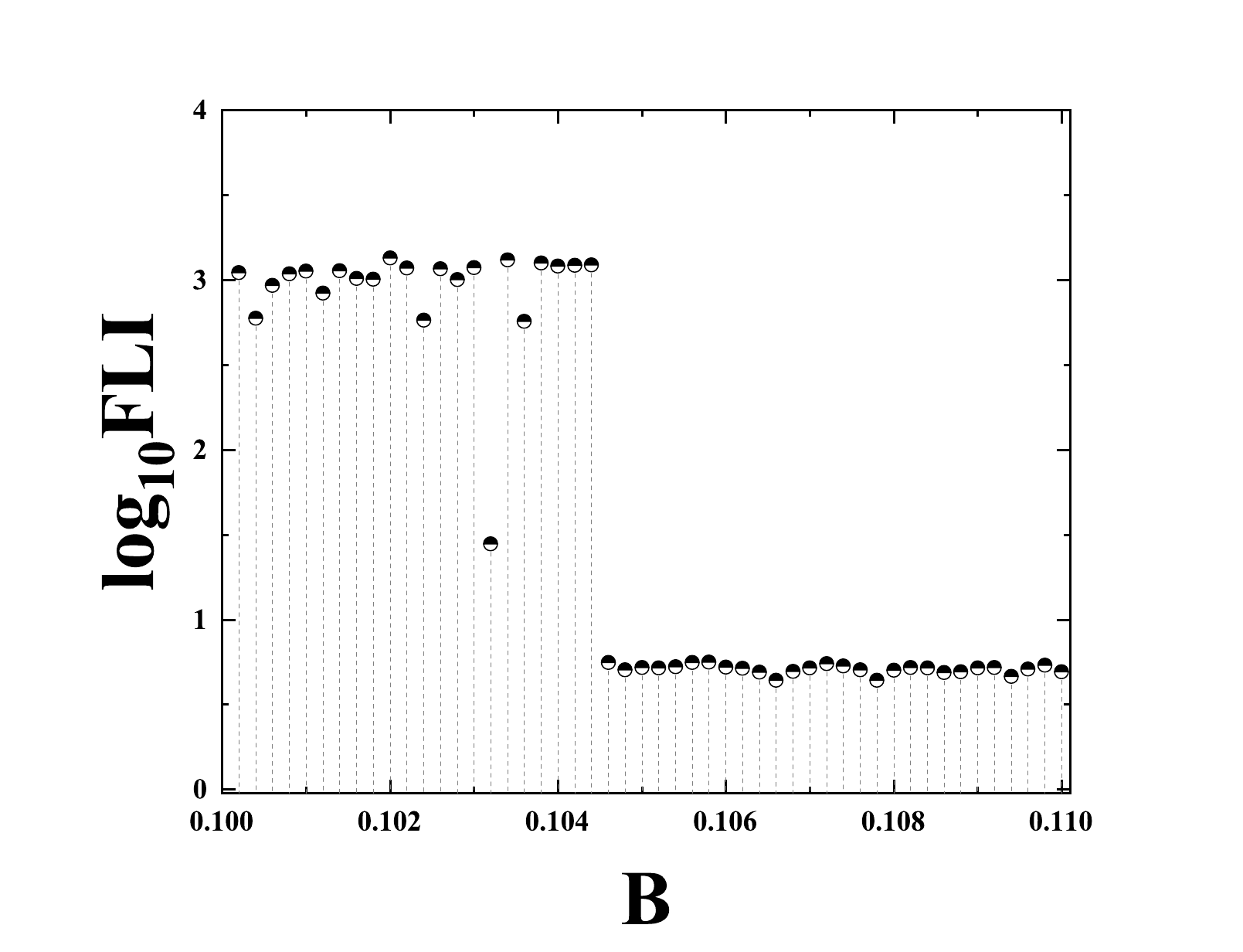}}
\subfigure[TRMI vs. $B$]{\includegraphics[width=0.4\columnwidth]{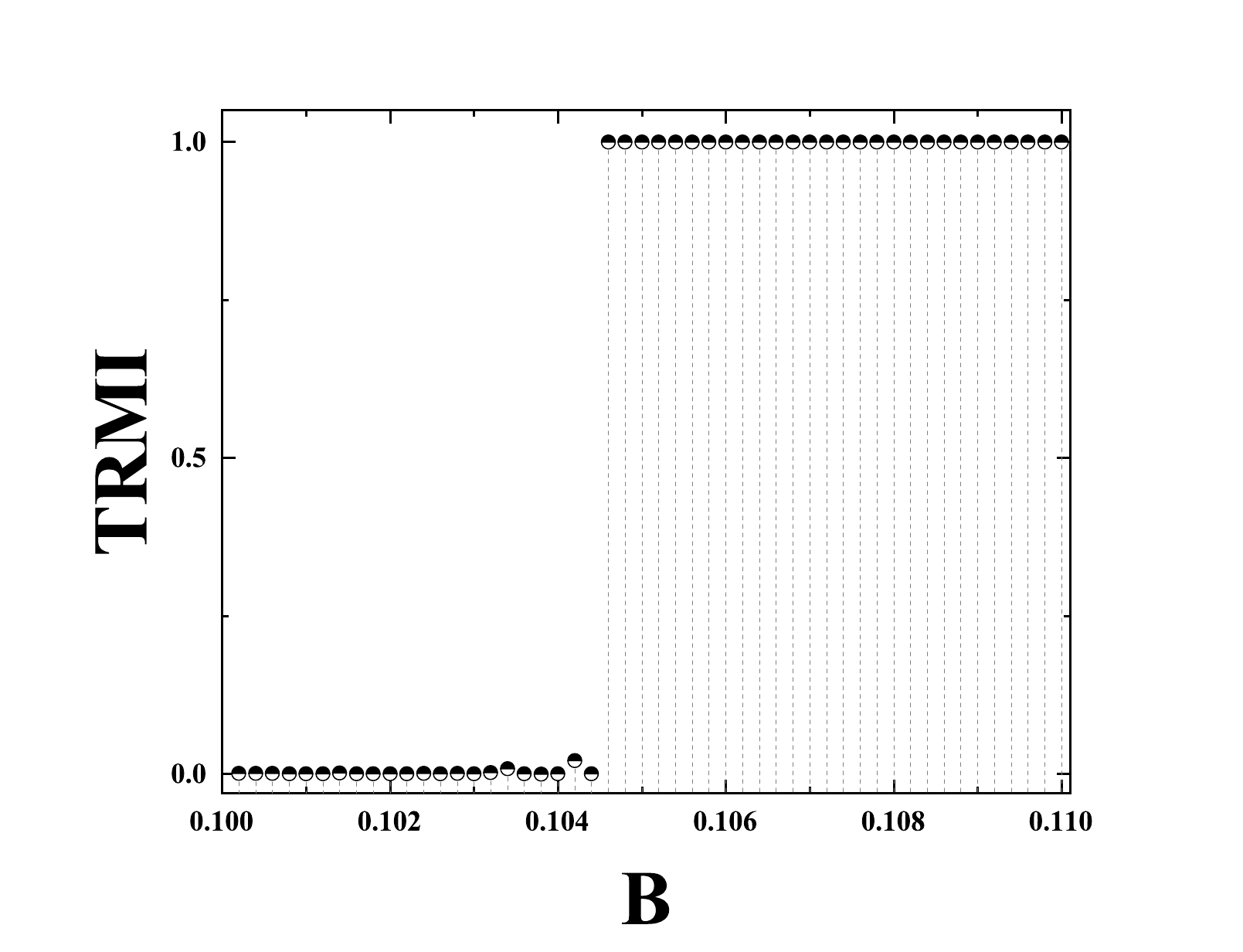}}\\
\subfigure[FLI vs. $E$]{\includegraphics[width=0.4\columnwidth]{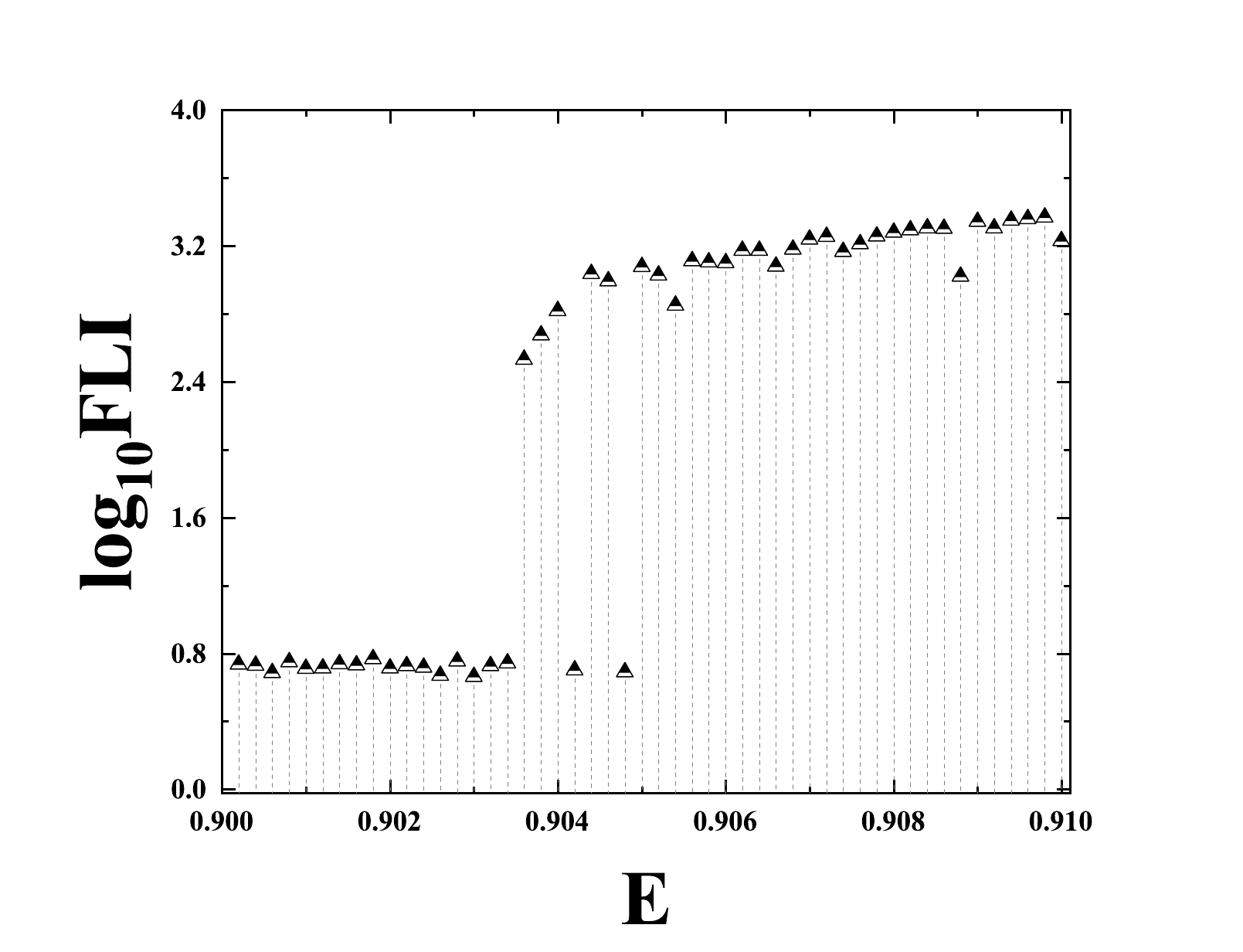}}
\subfigure[TRMI vs. $E$]{\includegraphics[width=0.4\columnwidth]{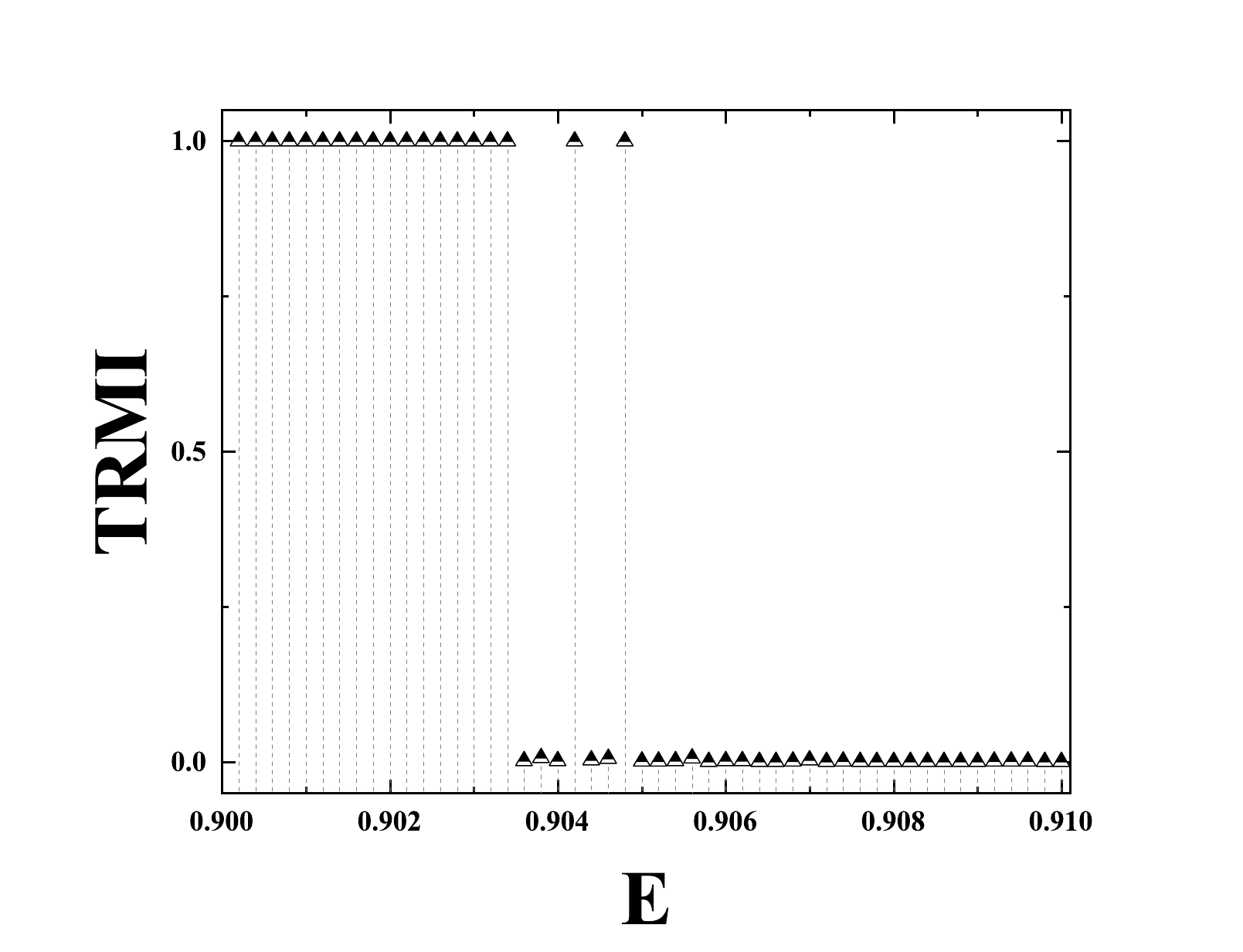}}\\
\subfigure[FLI vs. $L_z$]{\includegraphics[width=0.4\columnwidth]{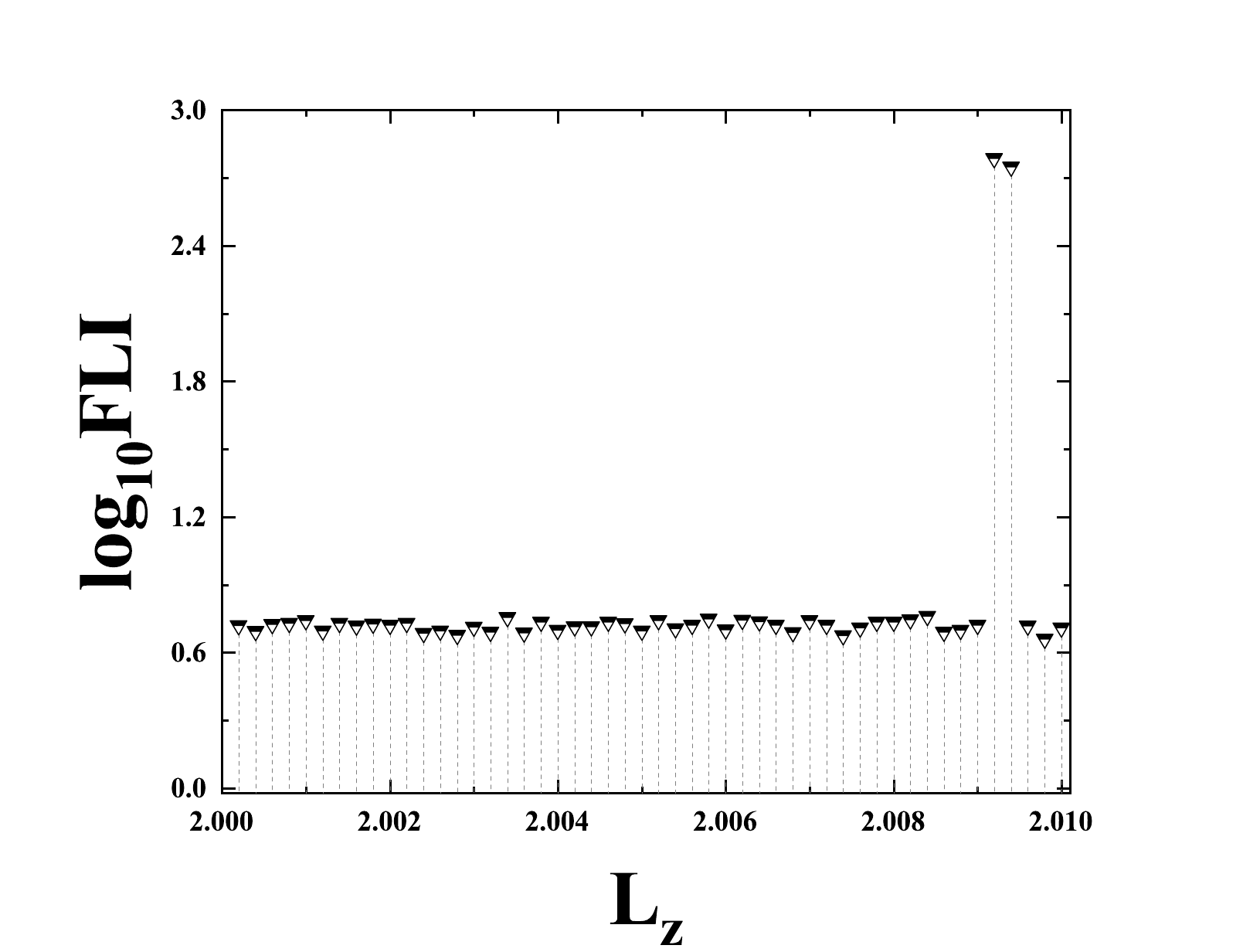}}
\subfigure[TRMI vs. $L_z$]{\includegraphics[width=0.4\columnwidth]{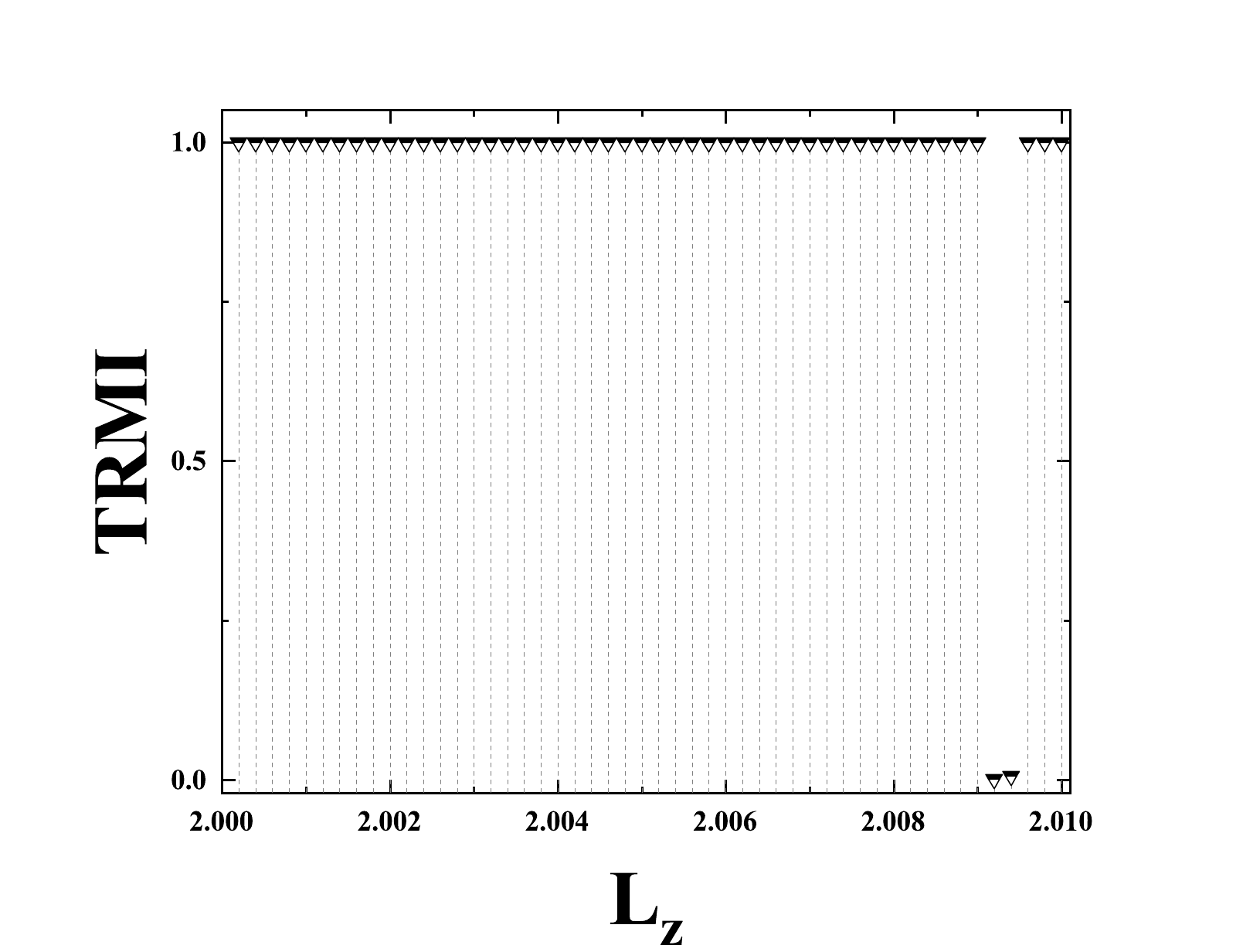}}
\caption{One-dimensional parameter scans comparing FLI (left column) and normalized TRMI (right column). The scans vary $B$ [(a),(b)], $E$ [(c),(d)], and $L_z$ [(e),(f)]. For all scans, the common parameters are fixed at $a=0.99$, initial radius $r=1.8$, polar angle $\theta=\pi/2$, and initial momenta $p_r=0$. The scanned ranges are: (a),(b) $B\in[0.1,0.11]$ with $E=0.905, L_z=2.0$; (c),(d) $E\in[0.9,0.91]$ with $L_z=2.0, B=0.1$; and (e),(f) $L_z\in[2.0,2.01]$ with $E=0.9, B=0.1$. The collapse of TRMI from values close to unity to values close to zero occurs in the same parameter intervals where FLI displays strong growth, indicating chaotic behavior.}
\label{fig:1d_scans}
\end{center}
\end{figure}

Fig~\ref{fig:1d_scans} compares TRMI with the conventional FLI benchmark in one-dimensional scans over the magnetic field strength $B$, the particle energy $E$, and the axial angular momentum $L_z$. In all three scans, TRMI remains close to unity in regular regimes, indicating that the reversed trajectory retains recoverable information about the forward trajectory. In the chaotic intervals, TRMI collapses toward zero, indicating that microscopic errors have been amplified to the coarse-grained scale and that the forward and reversed trajectories have become statistically decorrelated. These collapse intervals coincide with the regions where FLI displays strong growth. Thus TRMI acts as a reliable chaos diagnostic, while its physical interpretation is distinct from FLI: FLI measures geometric orbit separation, whereas TRMI measures time-reversal information loss.

Fig~\ref{fig:scaling} tests the finite-precision scaling for two chaotic orbits with very different orbital radii and background parameters. We inject controlled microscopic perturbations $\Delta_0$ and measure the operational information-loss time $t_q$ at which TRMI first reaches the threshold $q=0.5$. Writing the recorded step count as
\begin{equation}
    n_q=m\log_{10}(1/\Delta_0)+c,
\end{equation}
and using $t_q=h n_q$, comparison with $t_q=\lambda_{\theta,\mathrm{eff}}^{-1}\ln(1/\Delta_0)+\mathrm{const.}$ gives
\begin{equation}\label{eq:lambda_eff_from_slope}
    \lambda_{\theta,\mathrm{eff}}=\frac{\ln 10}{h m}.
\end{equation}
Here $\lambda_{\theta,\mathrm{eff}}$ is the effective growth rate extracted from the TRMI of the polar observable $x=\cos\theta$; it need not coincide exactly with the maximal Lyapunov exponent defined from the full phase-space norm. A common asymptotic range $\Delta_0\leq10^{-12}$ gives $m_1=1.020\times10^5$ and $m_2=9.700\times10^4$ integration steps per decade, corresponding to $\lambda_{\theta,\mathrm{eff}}^{(1)}=2.257\times10^{-4}$ and $\lambda_{\theta,\mathrm{eff}}^{(2)}=2.374\times10^{-4}$. The excellent linear fits, despite the substantially different absolute values of $t_q$, show that both trajectories obey the same logarithmic finite-precision law in the small-perturbation regime. Points at larger $\Delta_0$ are retained to display the departure from the asymptotic regime but are excluded from the fits.

{\em Cross-system logarithmic scaling.}\;\;\;
The finite-precision TRMI result can be compared with quantum and black-hole scrambling at the level of their leading logarithmic structure. Because the three systems use different observables and operational thresholds, the corresponding scrambling times generally contain a system-dependent additive constant,
\begin{equation}\label{eq:cross_system_scaling}
    \lambda_{\mathrm{eff}}t_{\mathrm{scr}}
    =\ln\mathcal{N}_{\mathrm{eff}}+C_{\mathrm{sys}}+o(1).
\end{equation}
We therefore introduce the intercept-corrected variables
\begin{equation}\label{eq:cross_system_coordinates}
    X=\ln\mathcal{N}_{\mathrm{eff}},\qquad
    Y=\lambda_{\mathrm{eff}}t_{\mathrm{scr}}-C_{\mathrm{sys}},
\end{equation}
for which the leading-log prediction is $Y=X$. Subtracting $C_{\mathrm{sys}}$ removes only the observable- and threshold-dependent intercept and does not change the fitted slope.

\begin{figure}[!htbp]
\begin{center}
\includegraphics[width=0.74\columnwidth]{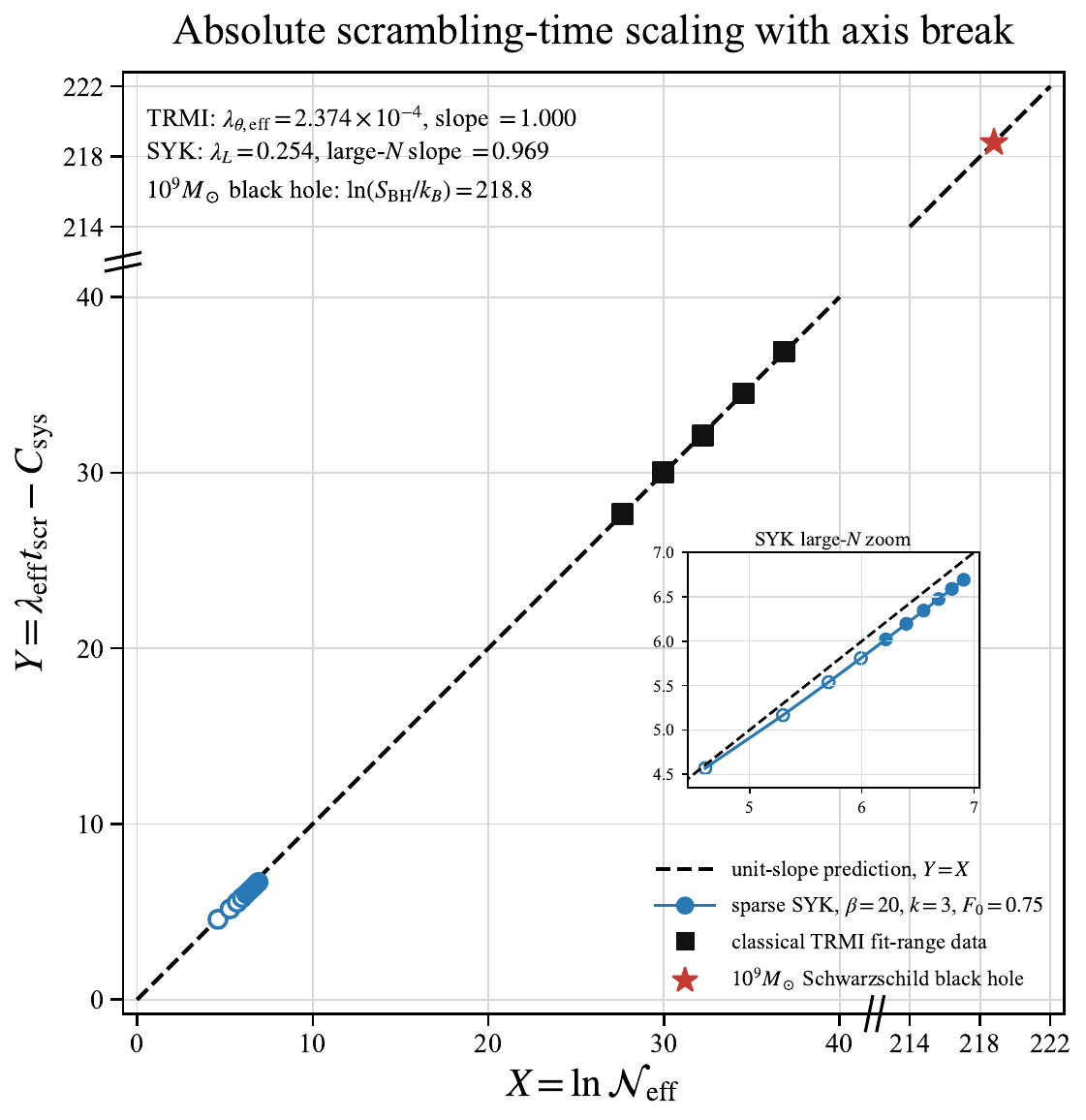}
\caption{Comparison of logarithmic scrambling-time scalings across sparse SYK, finite-precision classical chaos, and a Schwarzschild black hole. The horizontal variable is $X=\ln\mathcal{N}_{\mathrm{eff}}$, with $\mathcal{N}_{\mathrm{eff}}=N$ for SYK, $1/\Delta_0$ for TRMI, and $S_{\mathrm{BH}}/k_B$ for the black hole. The vertical variable is the intercept-corrected normalized time $Y=\lambda_{\mathrm{eff}}t_{\mathrm{scr}}-C_{\mathrm{sys}}$. Blue circles show the reconstructed large-$N$ sparse-SYK extrapolation at $\beta=20$, $k=3$, and $F_0=0.75$; open circles lie outside the $N\geq500$ fit range. Black squares show the $\Delta_0\leq10^{-12}$ fit-range data for classical orbit 2 in Fig.~\ref{fig:scaling}, normalized by $\lambda_{\theta,\mathrm{eff}}=2.374\times10^{-4}$. The red star is the leading-log prediction for a $10^9M_\odot$ Schwarzschild black hole at $X=Y=218.8$. The dashed line denotes the unit-slope reference $Y=X$. The omitted intervals $40<X<214$ and $40<Y<214$ are indicated by the breaks in both axes. The comparison concerns the common leading logarithmic structure; it does not identify the underlying classical, quantum, and gravitational state spaces.}
\label{fig:cross_system_scaling}
\end{center}
\end{figure}

The effective size entering $X$ has a system-specific meaning. For sparse SYK, $\mathcal{N}_{\mathrm{eff}}=N$ and $\lambda_{\mathrm{eff}}=\lambda_L$. The blue points in Fig.~\ref{fig:cross_system_scaling} are a large-$N$ extrapolation for $\beta=20$, sparsity $k=3$, and cutoff $F_0=0.75$, reconstructed from the reported finite-size relation for the saturation time \cite{Garcia-Garcia:2023jlu}. The extrapolated values $N=100,200,\ldots,1000$ give $\lambda_L=0.254$ and a large-$N$ slope $0.969$ when the $N\geq500$ points are fitted. For the classical TRMI data, $\mathcal{N}_{\mathrm{eff}}=1/\Delta_0$ and $\lambda_{\mathrm{eff}}=\lambda_{\theta,\mathrm{eff}}$. The black squares show orbit 2 of Fig.~\ref{fig:scaling} over the asymptotic interval $\Delta_0\leq10^{-12}$, normalized by the effective polar growth rate extracted from the same fit. Thus these points display the classical logarithmic law in dimensionless form rather than constitute an independent determination of its slope.

The SYK benchmark deserves emphasis, because it is the reference point that makes Fig.~\ref{fig:cross_system_scaling} experimentally meaningful. The Sachdev-Ye-Kitaev model describes $N$ Majorana fermions with random all-to-all couplings; in the large-$N$ limit it is maximally chaotic, saturating the Maldacena-Shenker-Stanford bound on $\lambda_L$, and it possesses a holographic dual with an emergent near-$\mathrm{AdS}_2$ geometry that reproduces central features of black-hole thermodynamics. It has consequently become a standard model in quantum information: it provides a tractable setting for operator growth and entanglement dynamics, underlies concrete protocols for recovering information from Hawking radiation, and serves as the canonical testbed for fast scrambling. Its Lyapunov exponent is moreover independent of the interaction sparsity \cite{Garcia-Garcia:2023jlu}, so the extrapolated points in Fig.~\ref{fig:cross_system_scaling} represent a genuine quantum fast scrambler rather than a model-specific artifact. The same properties have made SYK a target for quantum simulation on programmable devices: its real-time dynamics has been simulated on trapped-ion \cite{Granet:2026syk} and superconducting \cite{Jafferis:2022wrm} quantum processors, where its scrambling behavior is sought precisely because it is difficult to access classically. Placing the TRMI data on the same unit-slope line as this benchmark therefore carries a sharper message than a generic logarithmic fit: a finite-precision classical system reproduces the scaling law of a canonical quantum fast scrambler, despite having no Hilbert-space dimension, no entanglement, and no quantum correlations.

For a Schwarzschild black hole, the relevant effective size in the standard leading-log scrambling estimate is the dimensionless Bekenstein-Hawking entropy,
\begin{equation}
    \mathcal{N}_{\mathrm{eff}}=\frac{S_{\mathrm{BH}}}{k_B}
    =\frac{4\pi G M^2}{\hbar c},
\end{equation}
so that $\lambda_Lt_*\simeq\ln(S_{\mathrm{BH}}/k_B)$ at leading logarithmic order. For $M=10^9M_\odot$, $S_{\mathrm{BH}}/k_B\simeq1.05\times10^{95}$ and hence $\ln(S_{\mathrm{BH}}/k_B)=218.8$. This scale is far beyond the SYK and TRMI ranges, so both axes are broken between the classical and black-hole regimes in Fig.~\ref{fig:cross_system_scaling}.

The asymptotic TRMI points and the large-$N$ SYK extrapolation are therefore both consistent with an approximately unit logarithmic slope after their observable-dependent intercepts are removed, while the black-hole point represents the corresponding leading-log theoretical prediction. This agreement supports a structural correspondence between exponential instability and logarithmic information-loss times. It does not imply that the microscopic dynamics or state capacities of the three systems are physically identical.

{\em Discussion and conclusions.}\;\;\;
The results above identify a finite-precision form of classical information scrambling and show that fast scrambling is not an exclusively quantum phenomenon. Exact Hamiltonian dynamics remains deterministic and time-reversal invariant, so the loss measured by TRMI is not microscopic irreversibility or quantum nonunitarity. It is the loss of recoverable information after a microscopic precision scale $\Delta_0$ has been amplified by chaotic dynamics beyond the coarse-grained scale used to construct observable probability distributions. In regular motion this amplification is absent and time-reversal information is retained; in chaotic motion the reversed trajectory becomes statistically decorrelated from its past. The loss time follows the defining logarithmic scaling of quantum fast scrambling.

This establishes a quantitative classical-to-quantum correspondence. Fast scrambling in black holes and matrix-like quantum systems is controlled by a logarithm of the available quantum state capacity. In the present classical problem there is no Hilbert-space dimension and no black-hole entropy. Instead, the relevant capacity is $N_{\rm res}^{(q)}$, the number of distinguishable phase-space cells resolved within the threshold-dependent entropy-weighted support of a given trajectory by the microscopic precision $\Delta_0$. The correspondence is therefore information-dynamical rather than thermodynamic: both cases combine exponential instability with a finite state capacity to produce a logarithmic information-loss time. Its practical significance is that the information dynamics of quantum scrambling, normally accessible only in hard-to-control quantum many-body experiments, can be emulated by any chaotic Hamiltonian system evolved at finite precision, making classical chaos a controllable testbed for quantum information and quantum computing.

TRMI also complements existing chaos diagnostics. Poincare sections are intuitive but section-dependent, while Lyapunov exponents and FLI quantify geometric separation using nearby trajectories, initial distances, and threshold choices. Previous particle-pair mutual-information diagnostics showed that information measures can track orbital-state transitions in curved spacetime. TRMI advances this viewpoint by asking a single-trajectory question: how much information about the forward orbit remains recoverable after time reversal? The agreement with FLI in strongly chaotic intervals establishes its diagnostic reliability, while the precision-scaling test shows that its decay follows the finite-precision logarithmic law rather than serving only as a classifier.

Several qualifications remain. The quantitative value of $t_q$ depends on the chosen threshold, observable, finite sampling time, and coarse graining, and mixed phase spaces or sticky weak-chaos regimes may contain more than one effective time scale. These issues are natural targets for future work, together with multidimensional phase-space distributions and other non-integrable strong-gravity backgrounds. The central message, however, is robust: fast scrambling is not an exclusively quantum phenomenon. Finite-precision classical chaos reproduces its logarithmic time-scale structure through the loss of time-reversal mutual information, placing quantum scrambling within a broader class of phenomena that classical systems can emulate.

{\em Acknowledgements.}\;\;\;
This work is supported by the National Natural Science Foundation of China (NSFC) under Grant nos. 12275106 and 12235019.

\newpage

\begin{center}
\textbf{\large End Matter}
\end{center}

\vspace{0.4em}

{\em Implications for black-hole information: a layered information-theoretic perspective.}\;\;\;
Fast scrambling was introduced by Sekino and Susskind as an important ingredient in black-hole information dynamics \cite{Sekino:2008he}. The central tension is that a black hole appears thermal and largely featureless to an exterior observer, whereas quantum evolution is expected to preserve information globally. Our result does not address the unitarity of black-hole evaporation. It instead clarifies an operational distinction that is relevant to the paradox: global preservation of microscopic information is not the same as local recoverability under finite-resolution measurements.

TRMI quantifies the latter notion. Exact Hamiltonian evolution remains deterministic and time-reversal invariant, but chaotic amplification transfers initially resolvable information into progressively finer phase-space structures. Once these structures fall below the observational resolution, a coarse-grained measurement can no longer reconstruct the initial state, even though the exact trajectory remains formally reversible. The decay of TRMI therefore represents apparent information irrecoverability at finite precision, not microscopic destruction of information. This classical mechanism is structurally analogous to quantum scrambling, in which unitary evolution delocalizes initially local information into nonlocal many-body correlations that cannot be recovered from a small subsystem \cite{Hosur:2015ylk}.

This distinction suggests a layered information-theoretic perspective on black-hole observations. At an observational, coarse-grained level, classical chaos in particle motion, plasma dynamics, or accretion flows may rapidly erase accessible memory of initial conditions. Such dynamics can contribute to effective thermalization and apparent irreversibility in exterior signals without violating the time-reversal symmetry of the underlying classical equations. At a fundamental level, however, the preservation of information throughout black-hole formation and evaporation remains a quantum problem. The emergence of late-time correlations in Hawking radiation, global unitarity, and the associated quantum-information constraints are not established by the present classical calculation and still require a quantum-gravitational description.

The connection obtained here should therefore be understood as a correspondence between scaling structures. For finite-precision classical chaos,
\begin{equation}
    t_q\simeq\frac{1}{\lambda_{\theta,\mathrm{eff}}}
    \left[\ln N_{\mathrm{res}}+C_{\mathrm{cl}}\right],
    \qquad N_{\mathrm{res}}\sim\frac{1}{\Delta_0},
\end{equation}
whereas the leading logarithmic black-hole scrambling estimate can be written as
\begin{equation}
    t_*\simeq\frac{1}{\lambda_L}
    \left[\ln\!\left(\frac{S_{\mathrm{BH}}}{k_B}\right)
    +C_{\mathrm{BH}}\right].
\end{equation}
Both relations combine exponential instability with a finite effective information capacity. Nevertheless, $N_{\mathrm{res}}$ is a resolution-dependent number of distinguishable classical states, whereas $S_{\mathrm{BH}}/k_B$ is the dimensionless thermodynamic entropy of a black hole. Our results neither identify these quantities microscopically nor imply equality between classical phase-space cells and black-hole quantum microstates.

This viewpoint leads to a more limited but testable implication. If classical chaos controls the loss of memory in some exterior black-hole signals, correlation functions, time-reversal diagnostics, or variability statistics may exhibit logarithmic timescales governed by an effective Lyapunov exponent. Testing this possibility requires realistic general-relativistic plasma or accretion-flow simulations in which the observational resolution can be varied systematically. Astrophysical variability also depends on the black-hole mass, accretion state, plasma microphysics, and radiative transfer, so an observed light-curve timescale cannot by itself be identified with a scrambling time.

Finally, $t_q$ should be distinguished operationally from the classical Ehrenfest time $t_E$. Both can scale as $\lambda^{-1}\ln(1/\Delta_0)$ because both originate from exponential instability. The Ehrenfest time normally marks when a trajectory separation reaches a prescribed macroscopic scale, whereas the TRMI time marks when recoverable information in a specified coarse-grained observable falls below a chosen threshold. TRMI is therefore an observable-, resolution-, and threshold-dependent information-theoretic timescale, rather than evidence for a new fundamental irreversibility.

\onecolumngrid
\newpage

\begin{center}
\textbf{\large Supplemental Material: Classical Chaos as a Fast Scrambler}
\end{center}

\setcounter{equation}{0}
\setcounter{figure}{0}
\setcounter{table}{0}
\setcounter{page}{1}
\renewcommand{\theequation}{S\arabic{equation}}
\renewcommand{\thefigure}{S\arabic{figure}}
\renewcommand{\thetable}{S\arabic{table}}
\renewcommand{\thepage}{S\arabic{page}}
\renewcommand{\theHequation}{S\arabic{equation}}
\renewcommand{\theHfigure}{S\arabic{figure}}
\renewcommand{\theHtable}{S\arabic{table}}
\renewcommand{\theHsection}{S\arabic{section}}

\section{Derivation of the Analytical Probability Density Functions}

According to the geodesic equations in Kerr spacetime \cite{Carter:1968ks}, the proper time that the particle spends in a two-dimensional grid cell $[r,r+dr]\times[\theta,\theta+d\theta]$ is proportional to
\begin{equation}
P(r,\theta)\propto\frac{\Sigma}{\sqrt{R(r)}\sqrt{\Theta(\theta)}}=
\frac{r^2+a^2\cos^2\theta}{\sqrt{R(r)}\sqrt{\Theta(\theta)}}.
\end{equation}

When computing the radial PDF, we integrate over $\theta$. Dividing by $r^2$, we define the physical radial effective potential $V_{\mathrm{eff}}(r)=R(r)/r^4$. The radial marginal probability density is then
\begin{equation}
P(r)\propto \frac{f(r)}{\sqrt{V_{\mathrm{eff}}(r)}}\approx
\frac{\mathrm{Const}}{\sqrt{V_{\mathrm{eff}}(r)}}.
\end{equation}
Expanding $V_{\mathrm{eff}}(r)$ to first order around a turning point $r_0$, one obtains
\begin{equation}
V_{\mathrm{eff}}(r)\approx |V_{\mathrm{eff}}'(r_0)|\,|r-r_0|,
\end{equation}
and hence the grid statistics near the turning point become
\begin{equation}
N(r_0)\propto\int_0^{\Delta r}\frac{dr}{\sqrt{|V_{\mathrm{eff}}'(r_0)|\,|r-r_0|}}
=\frac{2\sqrt{\Delta r}}{\sqrt{|V_{\mathrm{eff}}'(r_0)|}}.
\end{equation}
The true physical effective force is given by
\begin{eqnarray}
V_{\mathrm{eff}}'(r)&=&-\frac{2M}{r^2}
-\frac{2[a^2(E^2-1)-L_z^2-Q]}{r^3}\nonumber\\
&&-\frac{6M[(aE-L_z)^2+Q]}{r^4}
+\frac{4a^2Q}{r^5}.
\end{eqnarray}

For the angular PDF, introducing $x=\cos\theta$, the angular effective potential becomes
\begin{equation}
\tilde{\Theta}(x)=\Theta(x)(1-x^2)\approx Q-Cx^2,
\end{equation}
where $C=Q+L_z^2+a^2(1-E^2)>0$. The probability density in $x$ space is therefore
\begin{equation}
P(x)\propto \frac{1}{\sqrt{Q-Cx^2}},
\end{equation}
which naturally produces a U-shaped angular profile.

\begin{figure}[ht!]
\begin{center}
\subfigure[Orbit (Weak Field)]{\includegraphics[width=0.33\columnwidth]{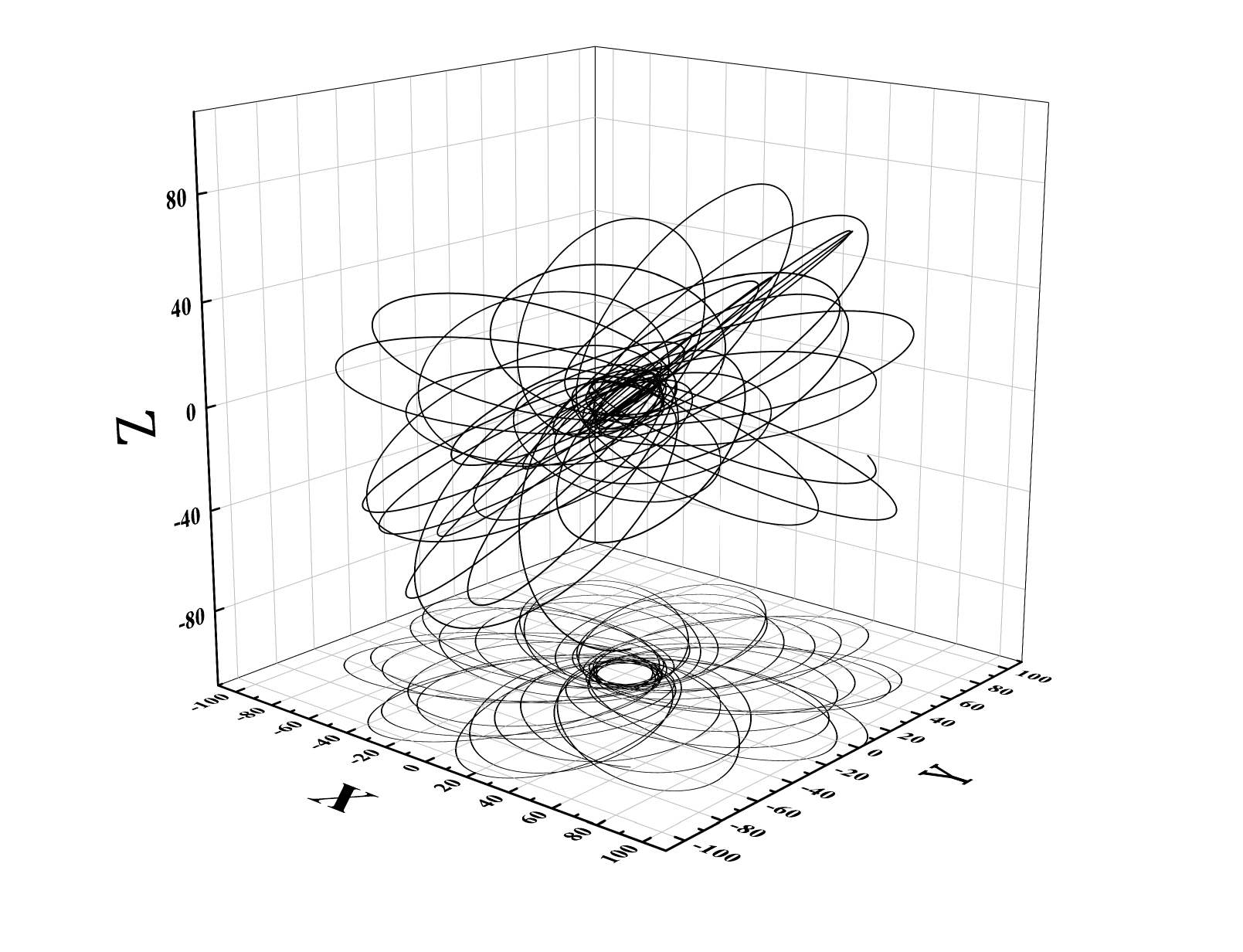}}
\subfigure[Orbit (Strong Field)]{\includegraphics[width=0.33\columnwidth]{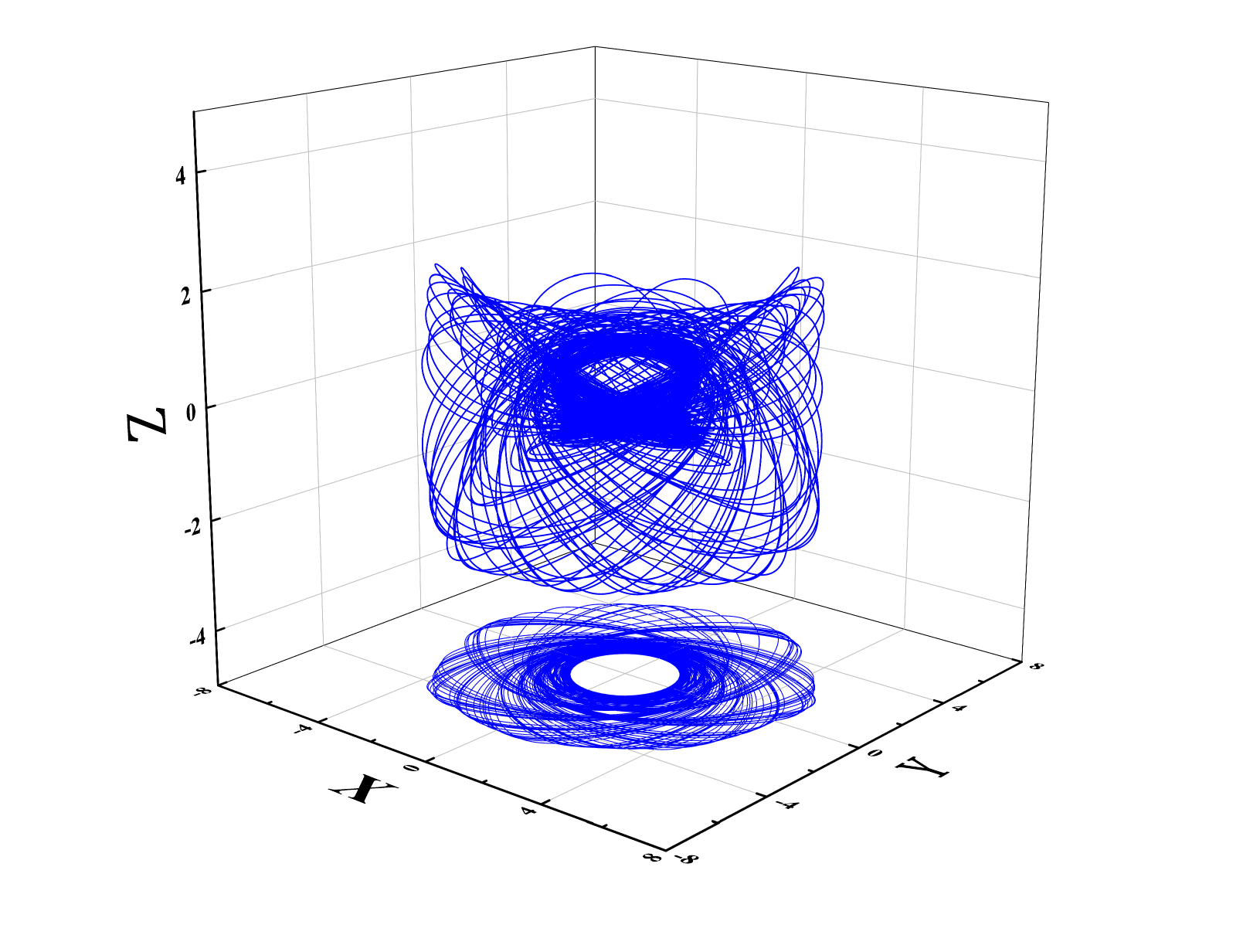}}\\
\subfigure[Radial PDF $P(r)$ (Weak Field)]{\includegraphics[width=0.33\columnwidth]{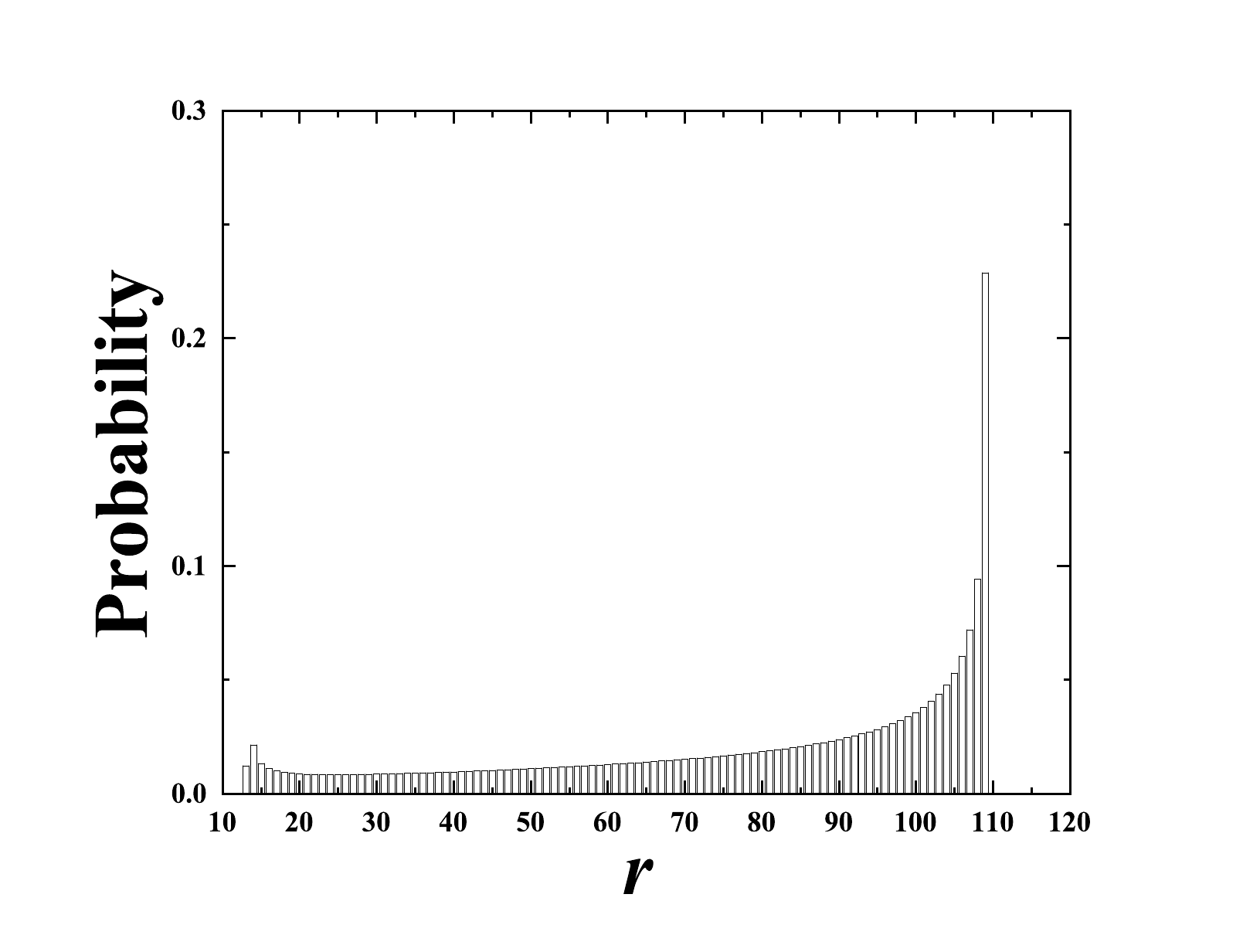}}
\subfigure[Radial PDF $P(r)$ (Strong Field)]{\includegraphics[width=0.33\columnwidth]{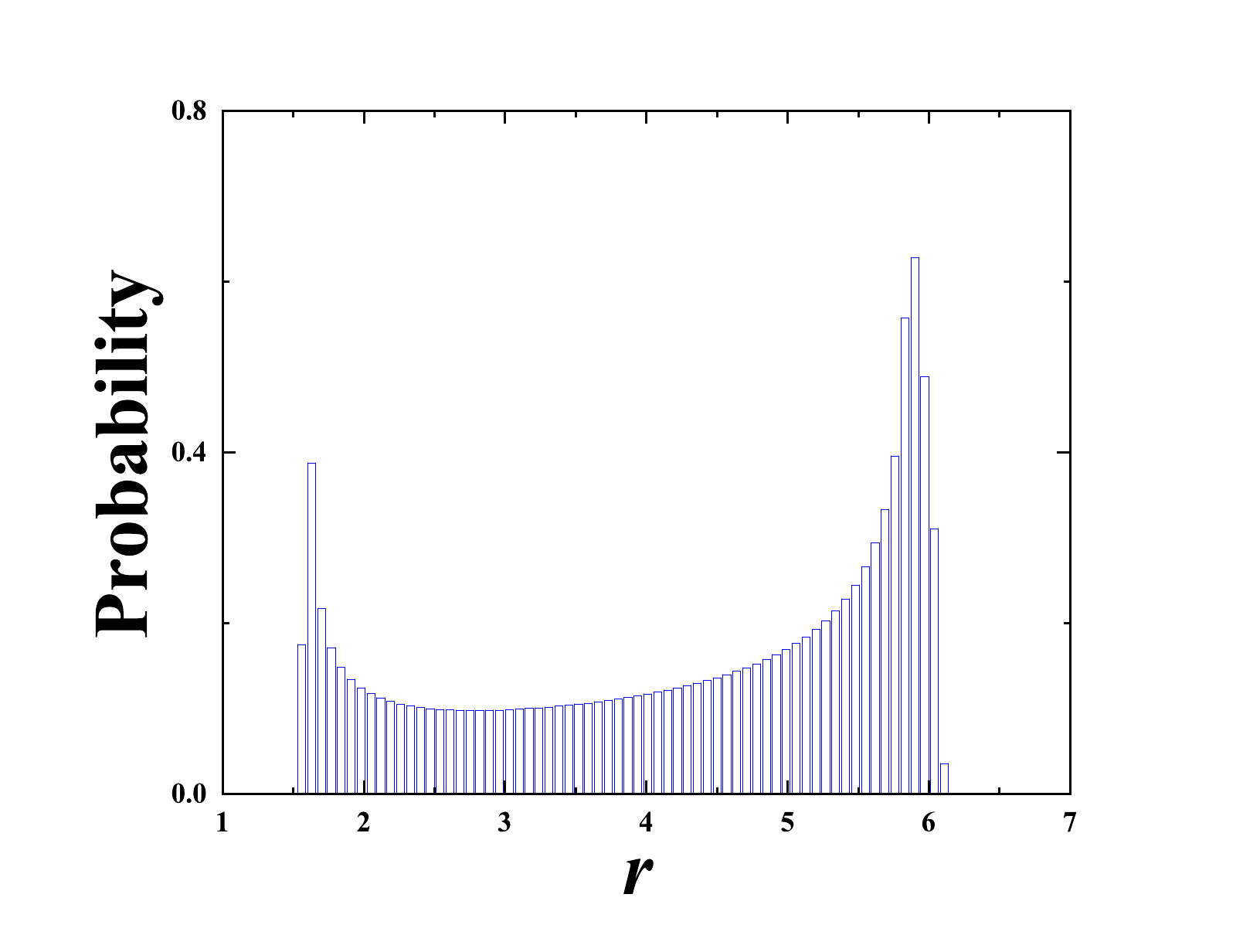}}\\
\subfigure[Angular PDF $P(\theta)$ (Weak Field)]{\includegraphics[width=0.33\columnwidth]{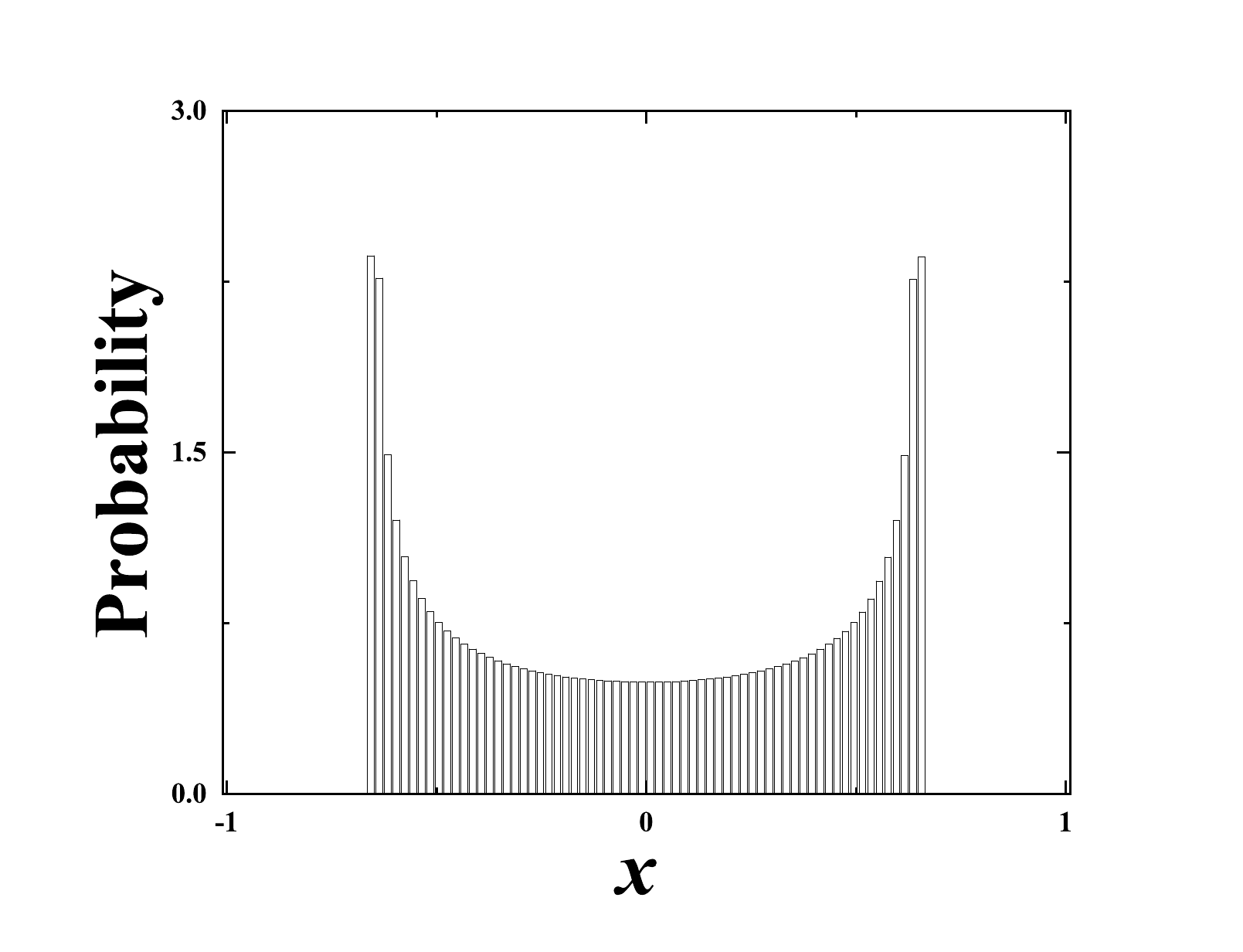}}
\subfigure[Angular PDF $P(\theta)$ (Strong Field)]{\includegraphics[width=0.33\columnwidth]{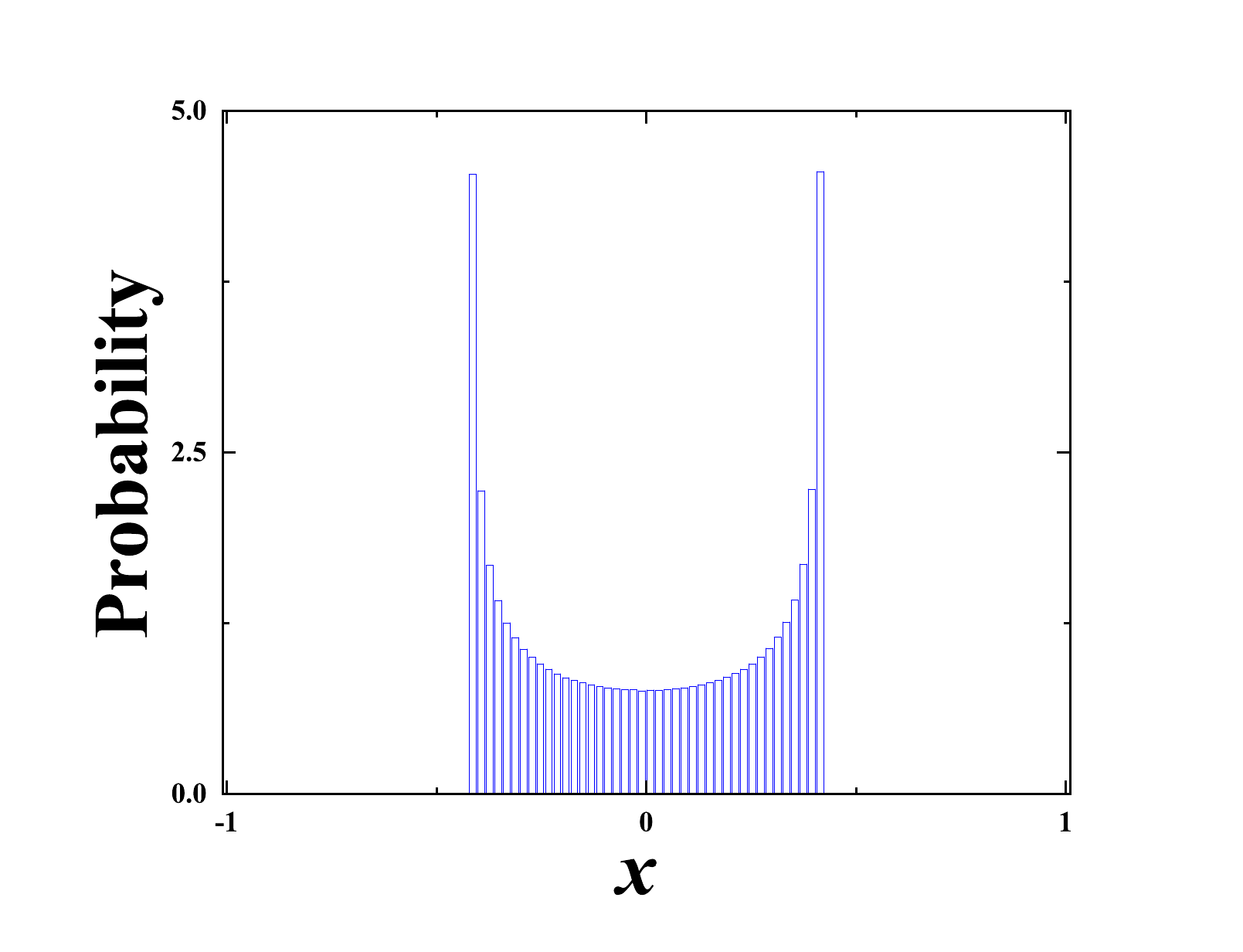}}
\caption{Analytical baseline of a test particle in integrable Kerr spacetime. The left column corresponds to the weak-field regime ($E=0.992$, $L_z=4$, $a=0.99$, initial $r=110$, $\theta=\pi/2$), where the radial PDF is dominated by the apoapsis peak. The right column corresponds to the extreme strong-field regime ($E=0.9$, $L_z=2$, $a=0.99$, initial $r=1.8$, $\theta=\pi/2$), where the competition between high-order swallowing and spin-repulsion terms flattens the periapsis barrier and strongly enhances the periapsis probability.}
\label{fig:pdf_baseline}
\end{center}
\end{figure}

The above analytical PDFs apply only to integrable Kerr orbits. Once an external electromagnetic field or another perturbation makes the system non-integrable, the radial and polar motions are no longer separable, so one generally cannot write a simple analytical PDF such as $P(r)\propto 1/\sqrt{V_{\mathrm{eff}}(r)}$. In that case, we construct an empirical PDF directly from the numerical trajectory by binning the data at a chosen resolution. For regular orbits, the forward and time-reversed trajectories still sample the same phase-space structure, so their coarse-grained statistical distributions remain highly consistent. For chaotic orbits, small numerical errors are exponentially amplified, and the reversed trajectory may sample a coarse-grained distribution different from that of the forward trajectory. TRMI is designed to measure the preservation or loss of this statistical correlation between the forward and time-reversed trajectories.

\section{Mutual Information for Particle Pair}

The mutual information for particle pair (MIPP) is an information-theoretic chaos indicator based on the statistical correlation between two nearby trajectories \cite{Cao:2024rvo}. Instead of integrating variational equations, the method evolves two particles whose initial conditions differ by a small perturbation and then measures how much information about one trajectory is retained in the other.

In a typical implementation, one first chooses a reference initial condition $z_0$ and constructs a neighboring orbit by perturbing one component of the initial data. For example, the second orbit may be initialized with
\begin{equation}
    r_0'=r_0+\delta r ,
\end{equation}
while the remaining variables are kept fixed or adjusted consistently with the Hamiltonian constraint. In Ref.~\cite{Cao:2024rvo}, the initial radial separation was taken to be $\delta r=10^{-8}$, with other separations also tested. The perturbation must be small enough for the two trajectories to represent neighboring initial conditions, but large enough to remain numerically resolvable. The practical criterion is that regular orbits should give a normalized MIPP close to unity, whereas chaotic orbits should give a value close to zero.

After the two trajectories are evolved in the same background, the same observable is extracted from both of them, producing two time series
\begin{equation}
    X=\{x_i\},\qquad Y=\{y_i\}.
\end{equation}
The two series are binned using the same partition, which gives the marginal distributions $p(x)$ and $p(y)$ and the joint distribution $p(x,y)$. The mutual information is then
\begin{equation}
I(X;Y)=
\sum_{x,y}p(x,y)\ln\frac{p(x,y)}{p(x)p(y)}
=H(X)+H(Y)-H(X,Y),
\end{equation}
and the normalized MIPP is defined as
\begin{equation}
    \bar I(X;Y)=\frac{I(X;Y)}{H(X,Y)}.
\end{equation}

For regular motion, two initially neighboring trajectories remain statistically correlated for long times, so knowing one time series substantially reduces the uncertainty of the other and $\bar I$ remains close to one. For chaotic motion, the initial separation is exponentially amplified and the two trajectories decorrelate. The joint distribution then approaches the product of the marginals,
\begin{equation}
    p(x,y)\simeq p(x)p(y),
\end{equation}
so that the mutual information tends to zero. MIPP therefore diagnoses orbital chaos through the loss of statistical dependence between a pair of nearby particle trajectories.

\section{Gaussian Conditional Distribution and Entropy Estimate}

For a chaotic orbit, an initial microscopic uncertainty $\Delta_0$ is exponentially amplified. We write the width of the time-reversal error distribution as
\begin{equation}
    \sigma(t)=\Delta_0 e^{\lambda t}.
\end{equation}
If only this variance is specified and no further microscopic information is assumed, the maximum-entropy conditional distribution is Gaussian,
\begin{equation}
p(y|x)=\frac{1}{\sqrt{2\pi\sigma^2(t)}}
\exp\left[-\frac{(y-x)^2}{2\sigma^2(t)}\right].
\end{equation}
The corresponding continuous conditional entropy is
\begin{equation}
h(Y|X)=\frac12\ln[2\pi e\sigma^2(t)]
=\ln(\sqrt{2\pi e}\Delta_0)+\lambda t.
\end{equation}
For a discrete probability distribution obtained with bin width $\Delta x$, the standard binning correction gives
\begin{equation}
H(Y|X)\simeq h(Y|X)-\ln\Delta x
=\ln\left(\frac{\sqrt{2\pi e}\Delta_0}{\Delta x}\right)+\lambda t.
\end{equation}
This estimate directly supports the linear decay of TRMI and the logarithmic scaling of the operational information-loss time,
\begin{equation}
    t_q\sim \lambda^{-1}\ln(1/\Delta_0).
\end{equation}


\begin{thebibliography}{99}

\bibitem{Sekino:2008he}
Y.~Sekino and L.~Susskind,
``Fast Scramblers,''
JHEP \textbf{10}, 065 (2008)
doi:10.1088/1126-6708/2008/10/065
[arXiv:0808.2096 [hep-th]].

\bibitem{Maldacena:2015waa}
J.~Maldacena, S.~H.~Shenker and D.~Stanford,
``A bound on chaos,''
JHEP \textbf{08}, 106 (2016)
doi:10.1007/JHEP08(2016)106
[arXiv:1503.01409 [hep-th]].

\bibitem{Hosur:2015ylk}
P.~Hosur, X.~L.~Qi, D.~A.~Roberts and B.~Yoshida,
``Chaos in quantum channels,''
JHEP \textbf{02}, 004 (2016)
doi:10.1007/JHEP02(2016)004
[arXiv:1511.04021 [hep-th]].

\bibitem{Goussev:2012swt}
A.~Goussev, R.~A.~Jalabert, H.~M.~Pastawski and D.~Wisniacki,
``Loschmidt echo,''
Scholarpedia \textbf{7}, no.8, 11687 (2012)
doi:10.4249/scholarpedia.11687
[arXiv:1206.6348 [nlin.CD]].

\bibitem{Rozenbaum:2016mmv}
E.~B.~Rozenbaum, S.~Ganeshan and V.~Galitski,
``Lyapunov Exponent and Out-of-Time-Ordered Correlator's Growth Rate in a Chaotic System,''
Phys. Rev. Lett. \textbf{118}, no.8, 086801 (2017)
doi:10.1103/PhysRevLett.118.086801
[arXiv:1609.01707 [cond-mat.dis-nn]].




\bibitem{Lohmiller:2024xxp}
W.~Lohmiller and J.~J.~Slotine,
``On computing quantum waves exactly from classical action,''
Proc. Roy. Soc. Lond. A \textbf{482}, no.2336, 20250413 (2026)
doi:10.1098/rspa.2025.0413
[arXiv:2405.06328 [quant-ph]].

\bibitem{Carter:1968ks}
B.~Carter,
``Hamilton-Jacobi and Schrodinger separable solutions of Einstein's equations,''
Commun. Math. Phys. \textbf{10}, no.4, 280-310 (1968)
doi:10.1007/BF03399503


\bibitem{Kopacek:2014moa}
O.~Kop{\'a}{\v{c}}ek and V.~Karas,
``Inducing chaos by breaking axial symmetry in a black hole magnetosphere,''
Astrophys. J. \textbf{787}, 117 (2014)
doi:10.1088/0004-637X/787/2/117
[arXiv:1404.5495 [astro-ph.HE]].



\bibitem{Xu:2024ble}
Z.~Xu, Z.~M.~Xu, D.~Ma, D.~Z.~Ma, W.~Cao, W.~F.~Cao and K.~Li,
``Chaotic motion of charged test particles in a Kerr-MOG black hole with explicit symplectic algorithms,''
Eur. Phys. J. C \textbf{85}, no.7, 770 (2025)
doi:10.1140/epjc/s10052-025-14425-1
[arXiv:2412.06122 [gr-qc]].


\bibitem{Gair:2007kr}
J.~R.~Gair, C.~Li and I.~Mandel,
``Observable Properties of Orbits in Exact Bumpy Spacetimes,''
Phys. Rev. D \textbf{77}, 024035 (2008)
doi:10.1103/PhysRevD.77.024035
[arXiv:0708.0628 [gr-qc]].



\bibitem{Contopoulos:2011dz}
G.~Contopoulos, G.~Lukes-Gerakopoulos and T.~A.~Apostolatos,
``Orbits in a non-Kerr Dynamical System,''
Int. J. Bifurc. Chaos \textbf{21}, 2261-2277 (2011)
doi:10.1142/S0218127411029768
[arXiv:1108.5057 [gr-qc]].


\bibitem{Semerak:2010lzj}
O.~Semerak and P.~Sukova,
``Free motion around black holes with discs or rings: between integrability and chaos - I,''
Mon. Not. Roy. Astron. Soc. \textbf{404}, 545-574 (2010)
doi:10.1111/j.1365-2966.2009.16003.x
[arXiv:1211.4106 [gr-qc]].



\bibitem{Suzuki:1996gm}
S.~Suzuki and K.~i.~Maeda,
``Chaos in Schwarzschild space-time: The motion of a spinning particle,''
Phys. Rev. D \textbf{55}, 4848-4859 (1997)
doi:10.1103/PhysRevD.55.4848
[arXiv:gr-qc/9604020 [gr-qc]].


\bibitem{Hartl:2003da}
M.~D.~Hartl,
``A Survey of spinning test particle orbits in Kerr space-time,''
Phys. Rev. D \textbf{67}, 104023 (2003)
doi:10.1103/PhysRevD.67.104023
[arXiv:gr-qc/0302103 [gr-qc]].


\bibitem{Li:2018wtz}
D.~Li and X.~Wu,
``Chaotic motion of neutral and charged particles in a magnetized Ernst-Schwarzschild spacetime,''
Eur. Phys. J. Plus \textbf{134}, no.3, 96 (2019)
doi:10.1140/epjp/i2019-12502-9
[arXiv:1803.02119 [gr-qc]].



\bibitem{Wu:2003pe}
X.~Wu and T.~Y.~Huang,
``Computation of Lyapunov exponents in general relativity,''
Phys. Lett. A \textbf{313}, 77-81 (2003)
doi:10.1016/S0375-9601(03)00720-5
[arXiv:gr-qc/0302118 [gr-qc]].

\bibitem{Wu:2006rx}
X.~Wu, T.~Y.~Huang and H.~Zhang,
``Lyapunov indices with two nearby trajectories in a curved spacetime,''
Phys. Rev. D \textbf{74}, 083001 (2006)
doi:10.1103/PhysRevD.74.083001
[arXiv:1006.5251 [gr-qc]].

\bibitem{Cao:2024rvo}
W.~Cao, Y.~Huang and H.~Zhang,
``Mutual information for a particle pair and its application to diagnose chaos in curved spacetime,''
Phys. Rev. E \textbf{111}, no.5, 054207 (2025)
doi:10.1103/PhysRevE.111.054207
[arXiv:2412.16931 [gr-qc]].

\bibitem{Cao:2026qvy}
W.~Cao, S.~Chen and H.~Zhang,
``Time-reversed Shannon entropy as a chaos indicator for non-integrable systems,''
[arXiv:2601.18422 [gr-qc]].




\bibitem{Shannon1948}
Claude E.~Shannon,
``A Mathematical Theory of Communication,''
Bell Syst. Tech. J. \textbf{27}, 379 (1948)
doi:10.1002/j.1538-7305.1948.tb01338.x.

\bibitem{Parrondo:2015}
J.~M.~R.~Parrondo, J.~M.~Horowitz and T.~Sagawa,
``Thermodynamics of information,''
Nat. Phys. \textbf{11}, 131-139 (2015)
doi:10.1038/nphys3230.

\bibitem{Cai:2017ihd}
R.~G.~Cai, X.~X.~Zeng and H.~Q.~Zhang,
``Influence of inhomogeneities on holographic mutual information and butterfly effect,''
JHEP \textbf{07}, 082 (2017)
doi:10.1007/JHEP07(2017)082
[arXiv:1704.03989 [hep-th]].



\bibitem{Jaynes:1957zza}
E.~T.~Jaynes,
``Information Theory and Statistical Mechanics,''
Phys. Rev. \textbf{106}, 620-630 (1957)
doi:10.1103/PhysRev.106.620

\bibitem{Jaynes:1957zz}
E.~T.~Jaynes,
``Information Theory and Statistical Mechanics. II,''
Phys. Rev. \textbf{108}, 171-190 (1957)
doi:10.1103/PhysRev.108.171

\bibitem{Wald:1974np}
R.~M.~Wald,
``Black hole in a uniform magnetic field,''
Phys. Rev. D \textbf{10}, 1680-1685 (1974)
doi:10.1103/PhysRevD.10.1680


\bibitem{Wu:2021rrd}
X.~Wu, Y.~Wang, W.~Sun and F.~Liu,
``Construction of Explicit Symplectic Integrators in General Relativity. IV. Kerr Black Holes,''
Astrophys. J. \textbf{914}, no.1, 63 (2021)
doi:10.3847/1538-4357/abfc45
[arXiv:2106.12356 [gr-qc]].



\bibitem{Garcia-Garcia:2023jlu}
A.~M.~Garc{\'\i}a-Garc{\'\i}a, C.~Liu and J.~J.~M.~Verbaarschot,
``Sparsity-Independent Lyapunov Exponent in the Sachdev-Ye-Kitaev Model,''
Phys. Rev. Lett. \textbf{133}, no.9, 091602 (2024)
doi:10.1103/PhysRevLett.133.091602
[arXiv:2311.00639 [hep-th]].

\bibitem{Granet:2026syk}
E.~Granet, Y.~Kikuchi, H.~Dreyer and E.~Rinaldi,
``Simulating sparse SYK model with a randomized algorithm on a trapped-ion quantum computer,''
npj Quantum Inf. \textbf{12}, 43 (2026)
doi:10.1038/s41534-026-01206-1.

\bibitem{Jafferis:2022wrm}
D.~Jafferis, A.~Zlokapa, J.~D.~Lykken, D.~K.~Kolchmeyer, S.~I.~Davis, N.~Lauk, H.~Neven and M.~Spiropulu,
``Traversable wormhole dynamics on a quantum processor,''
Nature \textbf{612}, 51-55 (2022)
doi:10.1038/s41586-022-05424-3.






\end{thebibliography}
\end{document}